\documentclass[12pt]{article}
\usepackage[utf8]{inputenc}
\usepackage[margin=1in]{geometry}
\usepackage{amsmath,amssymb}
\usepackage{bm}
\usepackage{graphicx}

\graphicspath{{Figures/}}
\usepackage{booktabs}
\usepackage{titlesec}
\usepackage{microtype}
\usepackage{xcolor}
\usepackage{cite}
\usepackage{hyperref}

\hypersetup{colorlinks=true,linkcolor=blue,citecolor=red,urlcolor=blue}

\newcommand{\figref}[2][]{\textcolor{blue}{Fig.~\ref{#2}#1}}

\renewcommand{\thesection}{\Roman{section}}
\renewcommand{\thesubsection}{\Alph{subsection}}

\titleformat{\section}[block]
  {\centering\normalfont\bfseries}{\thesection.}{0.6em}{\MakeUppercase}
\titleformat{\subsection}[block]
  {\normalfont\itshape}{\thesubsection.}{0.6em}{}
\titleformat{\subsubsection}[block]
  {\normalfont\itshape}{}{0em}{}
\titlespacing{\section}{0pt}{2ex plus 1ex minus .2ex}{1.6ex}
\titlespacing{\subsection}{0pt}{1.8ex plus 1ex minus .2ex}{1.2ex}
\titlespacing{\subsubsection}{0pt}{1.4ex plus 1ex minus .2ex}{0.8ex}

\title{\textbf{{\large Spatial Wave Coherence in the AlN Space Layer of
AlGaN/GaN HEMTs: Present in the Wave Field but Weak in the Net
Spreading Resistance}}}

\author{\normalsize Daosheng Tang,$^{1,2,3*}$\quad Rui Hu,$^{1}$\\[0.7em]
\begin{minipage}{\dimexpr\textwidth-2\tabcolsep\relax}\centering\footnotesize\itshape
$^{1}$School of Rail Transportation, Soochow University, Suzhou 215131, China\\
$^{2}$Jiangsu Key Laboratory of Power Batteries for Manned Aviation, Suzhou 215131, China\\
\scalebox{0.95}{$^{3}$Intelligent Urban Rail Engineering Research Center of Jiangsu Province, Suzhou 215131, China}\\
$^{*}$Corresponding author: dstang@suda.edu.cn (D.S. Tang)
\end{minipage}}

\date{\normalsize (Dated: \today)}

\begin{document}
\maketitle

\begin{center}{\bfseries Abstract}\end{center}
\noindent
The ultrathin AlN layer at the AlGaN/GaN interface of a
high-electron-mobility transistor (HEMT) adjoins the narrow electron
channel whose thermal resistance is dominated by lateral heat spreading.
Using atomistic Green's functions with B\"uttiker probes that switch
phase, we combine one- and two-dimensional models. A single AlN cavity
lowers the coherence indicator from near unity to about $0.3$ through
Fabry--P\'erot interference, and two-dimensional wave-field diagnostics
confirm genuine spatial coherence that vanishes under phase
randomization. The net spreading resistance, however, changes by only
$-5.9\%$, the small residual of opposing absorption and reinjection
effects. As a trace over frequencies and internal degrees of freedom, it
is insensitive to off-diagonal phase, and anharmonic anchors alter it by
less than $2\%$. Spatial wave coherence is real in the AlN monolayer but
does not control net lateral spreading, leaving the AlN shunt intact.

\vspace{1em}
\noindent\textbf{Keywords:} phonon coherence; spatial wave coherence;
AlN space layer; spreading thermal resistance; AlGaN/GaN
high-electron-mobility transistor; atomistic Green's function

\clearpage
\section{Introduction}

Gallium nitride high-electron-mobility transistors (GaN HEMTs) underpin
radio-frequency and power electronics because of their wide band gap, high
electron saturation velocity, and the two-dimensional electron gas (2DEG)
formed at the AlGaN/GaN heterointerface~\cite{tang2023review}. The high
power density is released within a few nanometers of this narrow channel,
so near-junction heat removal sets the electrical performance and
long-term reliability. Power generation is tied to the electronic
transport rather than spread over a uniformly heated plane: it
concentrates at the top of the GaN channel, and the heat must spread
laterally on its way to the heat sink. The near-junction thermal
resistance is therefore dominated by this lateral spreading rather than
by one-dimensional cross-plane conduction. Thermoreflectance imaging has
directly resolved ballistic-diffusive transport in operating GaN
transistors~\cite{liu2023obs}, and full-band phonon Monte Carlo
simulations describe the near-junction spreading beyond the reach of
Fourier-based analysis~\cite{shen2023pmc}, with the non-Fourier field
evolving as the electrical bias changes~\cite{shen2023bias}.

The coupling between heat generation and electronic transport defines two
complementary thermal-control routes, motivating co-design of electronic and thermal functions~\cite{vanerp2020}. The first acts on the heat source
itself: smoothing the electric field with field plates and engineering
the confining quantum well redistribute the spatial profile and the
strength of power generation~\cite{tang2025field}. The second acts on
heat spreading through lattice and interface thermal-conductivity
engineering. Heterogeneously integrated interfaces set the near-junction
thermal conductance of wide and ultrawide bandgap electronics, and their
systematic control is now an active design
target~\cite{cheng2022,feng2023}; multiscale thermal design automation
links atomistic phonon calculations to device-level thermal
management~\cite{cao2025tda}. Lattice-dynamics analyses further show that
interface- and size-induced anisotropy of the spreading thermal
conductivity provides an additional material-level
route~\cite{chen2026spread}.

In modern epitaxial stacks an ultrathin AlN layer, typically one to three
nanometers thick, is inserted at the AlGaN/GaN interface and participates
in both routes. Electrically, it deepens the confining quantum well and
suppresses alloy disorder scattering, which raises the 2DEG density and
mobility, including at high operating
temperatures~\cite{ko2017,bashkatov2024}; devices with an AlN space layer
show improved transport and recovery characteristics that track the
interface design and quality~\cite{zhang2017,huang2017}. Thermally, AlN
offers a higher thermal conductivity than the AlGaN barrier it partly
replaces and lies directly beside the narrow heat source, so it can serve
as an in-plane layer that diverts heat before the flow is constricted. Our
prior study, combining non-equilibrium molecular dynamics with
particle-based phonon Boltzmann transport, showed that the AlN layer
indeed strengthens lateral spreading and tunes the spreading resistance
under non-equilibrium heating~\cite{tang2026spreading}; measurements on
GaN-on-SiC heterostructures likewise resolve thickness-dependent thermal
conductances of the GaN epilayer and its interface when an AlN space
layer is present~\cite{wang2025}. Atomistic calculations on GaN/AlN
further show that coherent phonon interference can be engineered through
nano-phononic metamaterials and that the AlN thickness sets the
interfacial thermal
resistance~\cite{wu2023metamaterial,xue2025}.

Those particle-based treatments carry no phase information and therefore
cannot test whether such wave effects matter. At one to three nanometers
the AlN thickness is comparable to the wavelengths of thermally populated
phonons, so wave-like transport is anticipated but not guaranteed.
Coherent phonon heat conduction has been demonstrated in epitaxial
superlattices, where the thermal conductivity reaches a minimum and then
recovers as the periodicity enters the coherent
regime~\cite{luckyanova2012}; the wave nature of phonons has likewise
been used to tune heat conduction in phononic
crystals~\cite{maire2017}, and coherence-based theories add a wave
contribution to the particle-like population term to unify crystal and
glass transport~\cite{zhang2022,simoncelli2019,simoncelli2022}. Recent
work distinguishes the spatial coherence of multiply reflected waves from
the temporal coherence of individual branches and identifies
nanometer-scale coherence lengths in nanostructures and zone-folded
modes~\cite{chen2026,ni2026}. Room-temperature thermal-bridge
measurements on superlattice nanowires further reveal a
coherent-to-incoherent crossover through phonon interference that
survives phonon-phonon scattering~\cite{arya2025}. These results rest
largely on periodic, symmetrically bounded superlattices with
translational symmetry and Bragg band folding. The space layer in a real
HEMT is instead a single AlN cavity bounded by two chemically different
electrodes, the GaN buffer and the AlGaN barrier, and presents two
distinct interfaces without translational symmetry or Bragg folding.
Phonon localization and Anderson localization have been observed in
disordered superlattices and atomic
systems~\cite{luckyanova2018,ni2021anderson}. Interface mixing and
imperfect bonding can remove the coherent contribution even at atomic
periods~\cite{maranets2025}, so neither the survival of coherence across
such an asymmetric single cavity nor its effect on cross-plane conduction
and lateral spreading is established.

A controlled comparison that holds the structure fixed is required to
isolate this wave contribution. Attaching B\"uttiker probes within an
atomistic Green's function provides such a control: the geometry and
harmonic force constants remain fixed while the probe strength
continuously varies the phase memory, from a fully coherent limit to a
phase-randomized reference, and self-consistent probe reservoirs at zero
net current have long served as a model for inelastic scattering and
incoherent transport~\cite{buttiker1988,damato1990}. We apply this
controlled phase switch in two complementary geometries of the actual
asymmetric AlGaN/AlN/GaN stack. A one-dimensional cross-plane model first
establishes how strongly the wave field responds to phase, and a
two-dimensional $x$--$z$ model with first-principles interface coupling
blocks then asks two separate questions: whether spatial coherence
survives in the single cavity, and how much it changes the net spreading
resistance. The larger device-level temperature budget, dominated by the
substrate and bonding layers, is outside this near-junction model.

\section{Theory and computational methods}

\begin{figure}[htbp]
\centering
\includegraphics[width=0.92\textwidth]{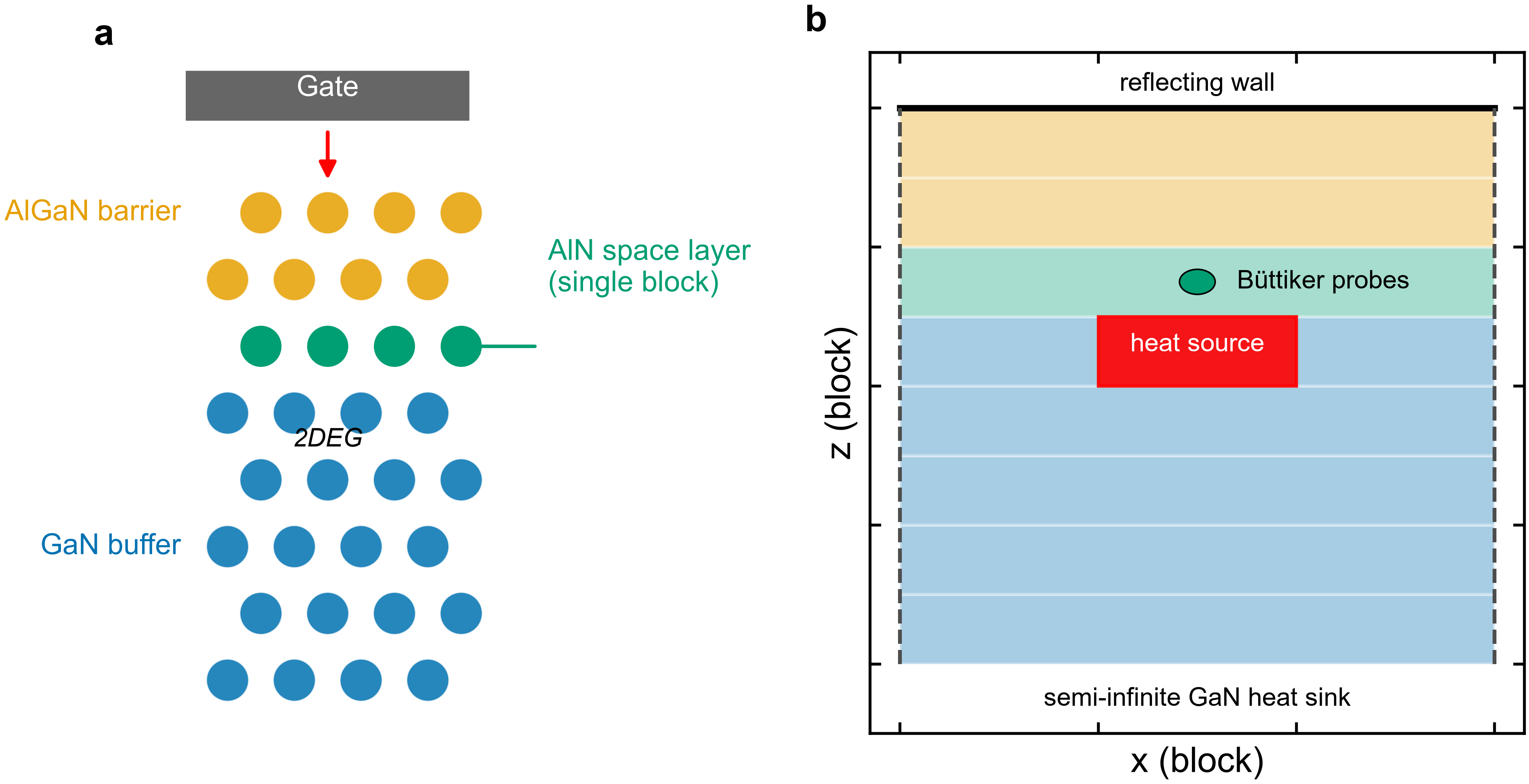}
\caption{Atomistic Green's-function models of the asymmetric
AlGaN/AlN/GaN stack. (a) Atomic layer stack of the HEMT, with the single
AlN space-layer block highlighted between the AlGaN barrier and the GaN
buffer, beside the two-dimensional electron gas (2DEG). (b) The abstract
2D $x$--$z$ model follows the real heat path from a narrow source beneath
the reflecting top, through the single AlN layer with B\"uttiker probes,
toward the semi-infinite GaN sink; the side boundaries are diffuse.
Schematic, not to scale.}
\label{fig1}
\end{figure}

We model the same asymmetric AlGaN/AlN/GaN stack with two complementary
AGF geometries (\figref{fig1}). The 1D cross-plane model retains in-plane
translational symmetry and carries no lateral current; its central region
is $[\mathrm{GaN}]_8[\mathrm{AlN}]_n[\mathrm{AlGaN}]_8$, with the AlN
thickness $n=0$--$19$ ($d=0$--$10$~nm, one block $\approx0.525$~nm) and
semi-infinite AlGaN and GaN electrodes introduced through self-energies.
Here $n=0$ is the AlN-free reference. The 2D $x$--$z$ model is built from
a grid of $12$-degree-of-freedom blocks stacked as
$[\mathrm{GaN}]_5[\mathrm{AlN}]_1[\mathrm{AlGaN}]_2$, with the
out-of-plane direction projected at $k_y=0$. The narrow source occupies
the two central columns in the block $i_z=4$ at the GaN channel top,
directly beneath the AlN layer ($i_z=5$); the top is a reflecting wall,
the bottom GaN block couples to a semi-infinite GaN sink, and the two side
boundaries are diffuse. The main 2D results use an in-plane extent
$N_X=12$, with $N_X=24$ used to confirm domain-size convergence.

The harmonic second-order force constants are obtained from
density-functional displaced supercells within Phonopy, with the acoustic
sum rule enforced, and form the mass-weighted dynamical matrix
$K=M^{-1/2}\Phi M^{-1/2}$. The substitutional AlGaN barrier is treated
within the virtual-crystal approximation, mixing the parent-binary force
constants and masses before mass weighting. To avoid arithmetic mixing at
the GaN/AlN interface, the cross-material coupling blocks are computed
directly from a $2\times2\times6$ coherent-interface supercell held at
the pseudomorphic GaN lattice with only the ions relaxed.

In the AGF framework the retarded Green's function is the inverse of
$(\omega^2+i\eta)I-K-\Sigma_{\mathrm{sink}}-\Sigma_p$, with the electrode
self-energy built from the Sancho--Rubio surface Green's
function~\cite{sancho1985}, and the coherent transmission follows from
the Caroli formula~\cite{caroli1971}. A B\"uttiker probe attached to a
block adds a purely imaginary on-site self-energy
\begin{equation}
\Sigma_p^{r}=-\frac{i}{2}\Gamma_p ,
\end{equation}
which absorbs incident phonons and erases their phase at fixed geometry
and force constants, rather than representing a physical scattering
rate~\cite{buttiker1986}. We use two complementary probe protocols. In
the conserved (B\"uttiker) protocol, a Keldysh term reinjects the absorbed
energy with a local-equilibrium occupation and solves each floating probe
self-consistently at zero net current, so particle number and energy are
conserved; setting $\Gamma_p=0$ recovers the fully coherent solution. In
the non-conserving absorb-only diagnostic, the retarded term is retained
but the reinjection is omitted, so the probe only removes energy and is
used solely to separate absorption from thermalization.

Probe placement is central to the interpretation. The intrinsic wave
effect is measured by placing the probe on the AlN layer only ($i_z=5$).
Placing probes additionally on the source-column block ($i_z=4$)
introduces a contact-like local thermalization of the heat source that is
not a property of the AlN layer; the two placements are kept distinct
throughout.

The Green's functions also provide wave-resolved diagnostics. The inverse
participation ratio of a normalized mode,
\begin{equation}
\mathrm{IPR}=\sum_{r}|\psi_r|^4 ,
\end{equation}
is small ($\sim1/N$) for a delocalized field and large for a localized
one. A spatial Fourier transform of the in-plane wave field gives the
$\pm k$ standing-wave fraction, a wave-packet displacement correlation
gives the spatial coherence length $\ell_c$, and diagonalizing the
transmission matrix gives the transmission eigenchannels and their
participation. These model-internal quantities distinguish a delocalized
coherent field from a localized, dephased one.

For the 1D model we define the coherence indicator
\begin{equation}
f_{\mathrm{coh}}=\frac{G(\Gamma_B=0)}{G(\Gamma_B=0.01)},
\label{eq:fcoh}
\end{equation}
a protocol-defined ratio, independent of area normalization, that is near
unity when phase memory does not alter the conductance and below unity
when coherent interference suppresses it.

For the 2D model the conductance follows from the Landauer integral at
$300$~K. A narrow source gives the total resistance $R_{\mathrm{tot}}$ and
a full-width source, which carries no lateral current, gives the
one-dimensional reference $R_{\mathrm{1D}}$, so the spreading resistance
\begin{equation}
R_{\mathrm{sp}}=R_{\mathrm{tot}}-R_{\mathrm{1D}}
\label{eq:rsp}
\end{equation}
is the part attributable to lateral spreading. Across all computed
configurations $R_{\mathrm{sp}}$ is non-negative.

\section{Results and discussion}

\subsection{Cross-plane wave coherence of the single cavity}
\begin{figure}[htbp]
\centering
\includegraphics[width=\textwidth]{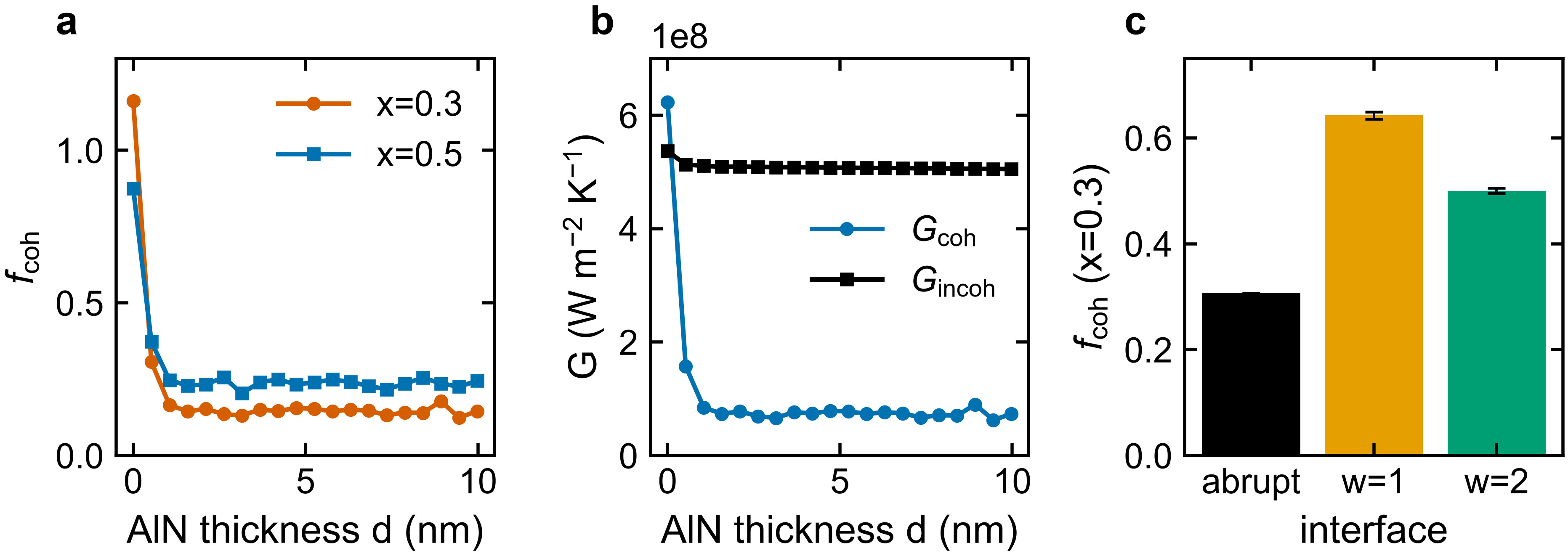}
\caption{1D cross-plane coherence and its recovery by disorder.
(a) Coherence indicator $f_{\mathrm{coh}}=G(\Gamma_B=0)/G(\Gamma_B=0.01)$
versus AlN thickness $d$ for Al compositions $x=0.3$ and $0.5$: it falls
from near unity at $n=0$ to about $0.3$ after one block and then stays on
a low plateau. (b) Coherent conductance $G_{\mathrm{coh}}$ and
phase-randomized conductance $G_{\mathrm{incoh}}$: $G_{\mathrm{coh}}$
collapses at the first block whereas $G_{\mathrm{incoh}}$ is nearly
thickness-independent. (c) $f_{\mathrm{coh}}$ at $n=1$, $x=0.3$ for the
abrupt interface and for cell-level Al/Ga interdiffusion over $w=1,2$
atomic layers; chemical disorder randomizes the reflected phase and
partly restores the conductance.}
\label{fig2}
\end{figure}

The 1D coherence indicator [Eq.~\eqref{eq:fcoh}], conductances, and the
disorder test are shown in \figref{fig2}. At the AlN-free reference
$n=0$, $f_{\mathrm{coh}}=1.16$ at $x=0.3$ and $0.87$ at $x=0.5$. The
reference is not exactly unity: even without a cavity, the probes modify
the transmission through the single GaN/AlGaN interface, leaving a
protocol-dependent baseline of about $\pm15\%$. We therefore read the
single-block value against this baseline rather than against unity.
Adding a single AlN block changes the indicator abruptly: at $n=1$ it
falls to $0.307$ at $x=0.3$ and $0.373$ at $x=0.5$, and a second block
lowers it further to $0.165$ and $0.247$. Beyond the first few blocks the
indicator stays on a low plateau of about $0.13$--$0.18$ at $x=0.3$ and
$0.20$--$0.26$ at $x=0.5$, with no systematic trend over
$d=0.5$--$10$~nm.

The two conductances in \figref[b]{fig2} account for this behavior. The
coherent conductance collapses from $6.23\times10^8$~W\,m$^{-2}$\,K$^{-1}$
at $n=0$ to $1.57\times10^8$ at $n=1$, whereas the phase-randomized
conductance changes only from $5.37\times10^8$ to
$5.05\times10^8$~W\,m$^{-2}$\,K$^{-1}$ over the full thickness range, a
reduction of about $5.9\%$. The low $f_{\mathrm{coh}}$ therefore comes
from the coherent channel rather than from a change in the particle-like
conductance: the single AlN layer and its two interfaces form a compact
Fabry--P\'erot cavity in which multiply reflected waves retain phase and
interfere destructively, while the phase-randomized reference is set by
spectral overlap and interface mismatch and is largely insensitive to
cavity thickness.

Short-range chemical disorder removes this phase sensitivity. Cell-level
Al/Ga interdiffusion raises the indicator from $0.307$ for the abrupt
interface to $0.643$ at width $w=1$ and $0.500$ at $w=2$, with the
ensemble standard error below $0.01$ (\figref[c]{fig2}). The
interdiffusion breaks the in-plane translational symmetry and randomizes
the reflected phase, moving transport toward the particle-like reference.
The abrupt, well-bonded interface thus preserves the coherent
interference, whereas chemical disorder removes it. This establishes, in
the simplest geometry, that the wave field is strongly phase sensitive.

\subsection{Coherence survival at the operating temperature}
\begin{figure}[htbp]
\centering
\includegraphics[width=0.92\textwidth]{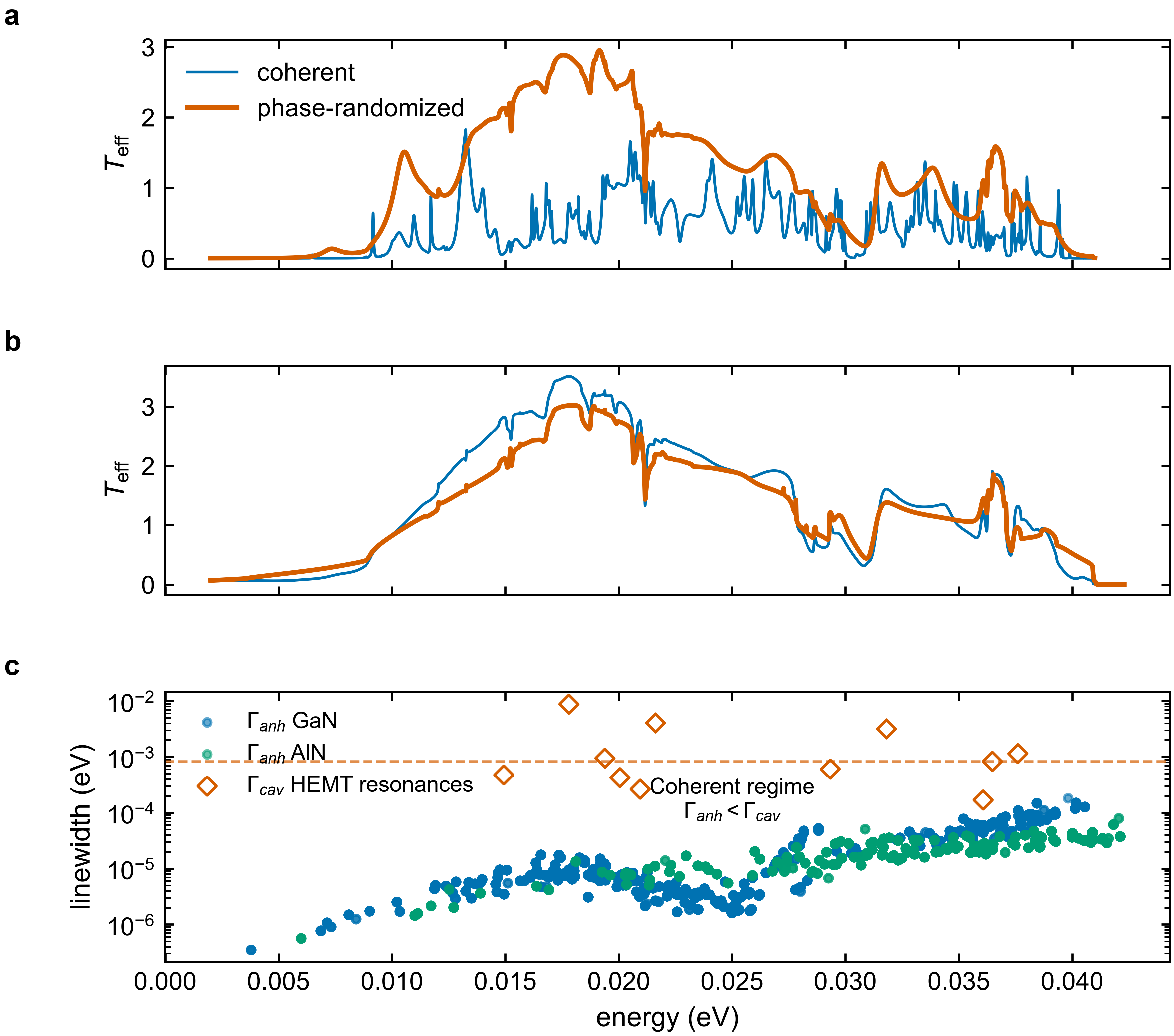}
\caption{Coherence-survival criterion at $300$~K. (a) Effective
transmission of the coherent cavity, with narrow resolved resonances,
against the smooth phase-randomized reference. (b) The same comparison
after spectral averaging. (c) First-principles anharmonic linewidths
$\Gamma_{\mathrm{anh}}$ of GaN and AlN versus the HEMT cavity-resonance
width $\Gamma_{\mathrm{cav}}$ on a logarithmic scale. Because
$\Gamma_{\mathrm{anh}}<\Gamma_{\mathrm{cav}}$ throughout the working
range, the cavity resonances and their coherent field survive at the
operating temperature.}
\label{fig3}
\end{figure}

Before turning to the 2D transport, we establish that the coherent field
is not destroyed by real anharmonic broadening at $300$~K. The
linewidth comparison in \figref{fig3} contrasts the first-principles
anharmonic linewidths $\Gamma_{\mathrm{anh}}$ of bulk GaN and AlN with
the width $\Gamma_{\mathrm{cav}}$ of the HEMT cavity resonances. The
effective transmission of the coherent cavity is built from narrow,
sharply resolved resonances, whereas the phase-randomized reference is
smooth. Across the spectrum, $\Gamma_{\mathrm{anh}}$ lies roughly one to
two orders of magnitude below $\Gamma_{\mathrm{cav}}$, so the cavity
resonances are not washed out by phonon--phonon scattering at the
operating temperature: the working region sits in the coherent regime,
$\Gamma_{\mathrm{anh}}<\Gamma_{\mathrm{cav}}$.

\subsection{The 2D wave field is genuinely coherent}
We now ask whether spatial coherence survives in the device-like 2D
geometry. The wave-resolved diagnostics are summarized in
\figref[a,b,c]{fig4}. The coherent field is delocalized: its inverse
participation ratio is low, $0.07$--$0.10$, close to the fully extended
value $1/N=0.0625$, and its spatial Fourier transform carries sharp
$\pm k$ standing-wave components that reach $0.39$--$0.46$ at the mid and
high frequencies. The wave-packet spatial coherence length is about
$1.24$~nm, roughly four block spacings, and the dominant transmission
eigenchannels spread laterally across the interface rather than staying
above the source.

\begin{figure}[htbp]
\centering
\includegraphics[width=0.95\textwidth]{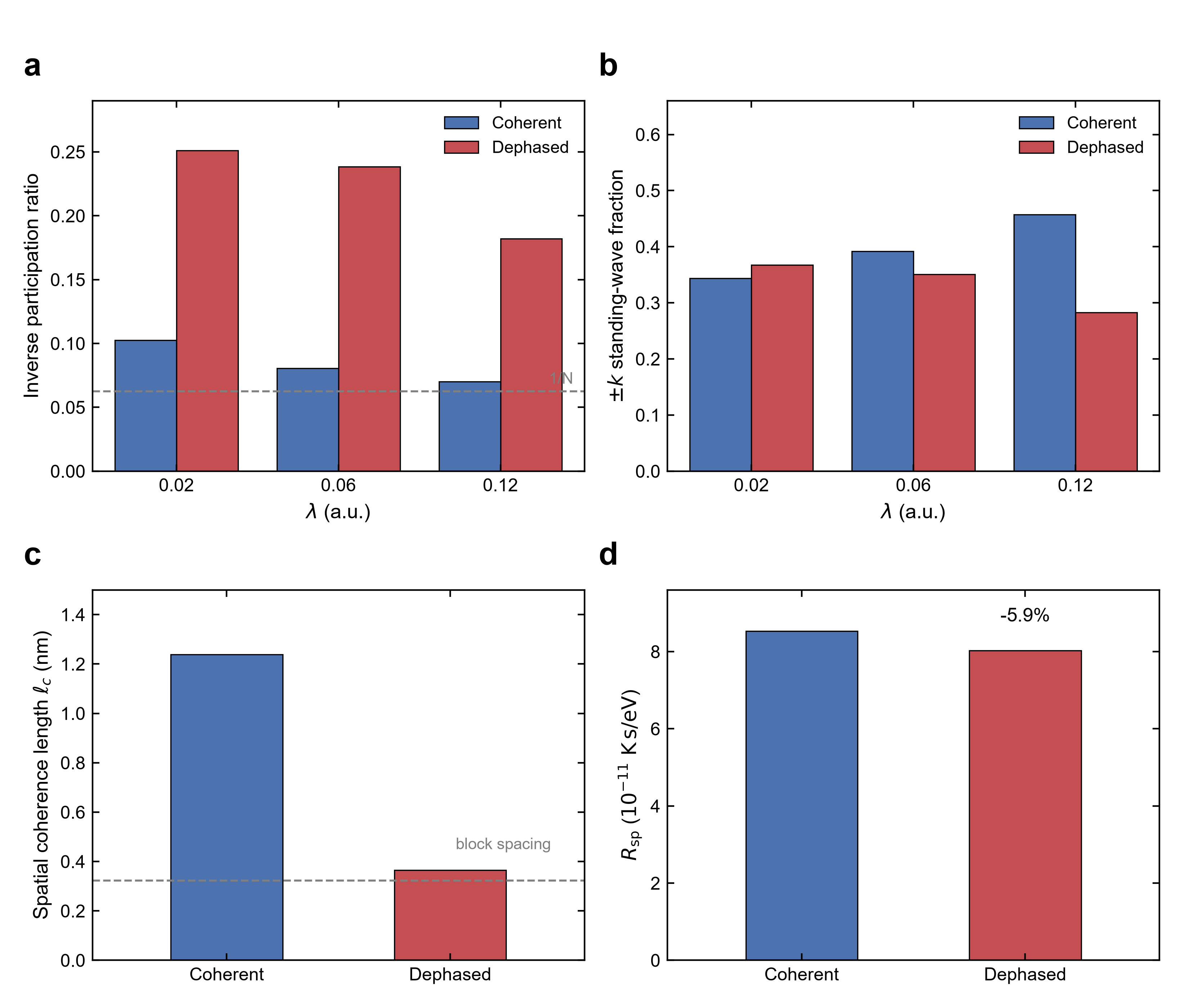}
\caption{Wave-resolved diagnostics and the net spreading resistance for
a single $0.525$~nm AlN layer. (a) Inverse participation ratio and
(b) $\pm k$ standing-wave fraction of the in-plane wave-field Fourier
transform at three $\lambda$, comparing the coherent field with a
conserved B\"uttiker-dephased field; the dashed line in (a) marks the
fully extended value $1/N$. (c) Wave-packet spatial coherence length,
with the dashed line at the block spacing. (d) Net spreading resistance
of the coherent and dephased states. The coherent field is delocalized
and wave-like with a long coherence length, and dephasing localizes it
and collapses the coherence length, yet the net spreading resistance
changes by only $-5.9\%$ (and $-7.5\%$ at $N_X=24$).}
\label{fig4}
\end{figure}

When a conserved probe is applied to the AlN layer, these signatures are
removed in a regular way. The inverse participation ratio rises by a
factor of about $2.4$--$2.9$, the $\pm k$ standing-wave components
collapse toward a smooth $k=0$ envelope, the coherence length contracts
to about $0.37$~nm, roughly one block spacing, and the eigenchannels
become localized. At the lowest frequency the standing-wave fraction is
already small and changes little, but the contrast is clear at the mid and
high frequencies that carry most of the heat. The systematic
disappearance of the same set of features under phase randomization
confirms that the coherent field is a real wave effect rather than a
numerical artifact.

\subsection{The net spreading resistance is only weakly affected}
The strong change in the wave field does not translate into a strong
change in the net transport. Under the conserved AlN-only protocol,
$R_{\mathrm{sp}}$ changes by only $-5.9\%$ at $N_X=12$, from
$8.53\times10^{-11}$ to $8.03\times10^{-11}$~K\,s/eV
(\figref[d]{fig4}). The sign and magnitude are reproduced at the larger
domain $N_X=24$, where the corresponding change is $-7.5\%$, so the small
effect is robust to domain size rather than being a finite-domain artifact.

The band-resolved analysis shows that this is not a cancellation between
frequency bands. Every band changes only weakly and in the same direction:
the narrow-source conductance changes by $+0.8\%$, $+1.5\%$, and
$+4.9\%$ across the low, middle, and high frequency intervals, for a net
conductance change of $+1.5\%$, and the cumulative spreading resistance
converges monotonically to the $-5.9\%$ value. Numerical settings likewise
do not set the result: increasing the energy grid from $400$ to $800$
points moves the change only from $-5.90\%$ to $-5.46\%$, and varying the
probe strength over a factor of four ($\Gamma_p=0.05,0.10,0.20$) gives
$-4.5\%$, $-5.9\%$, and $-7.1\%$, a saturated, non-divergent response.

\subsection{Why the integrated resistance is insensitive}
\begin{figure}[htbp]
\centering
\includegraphics[width=0.78\textwidth]{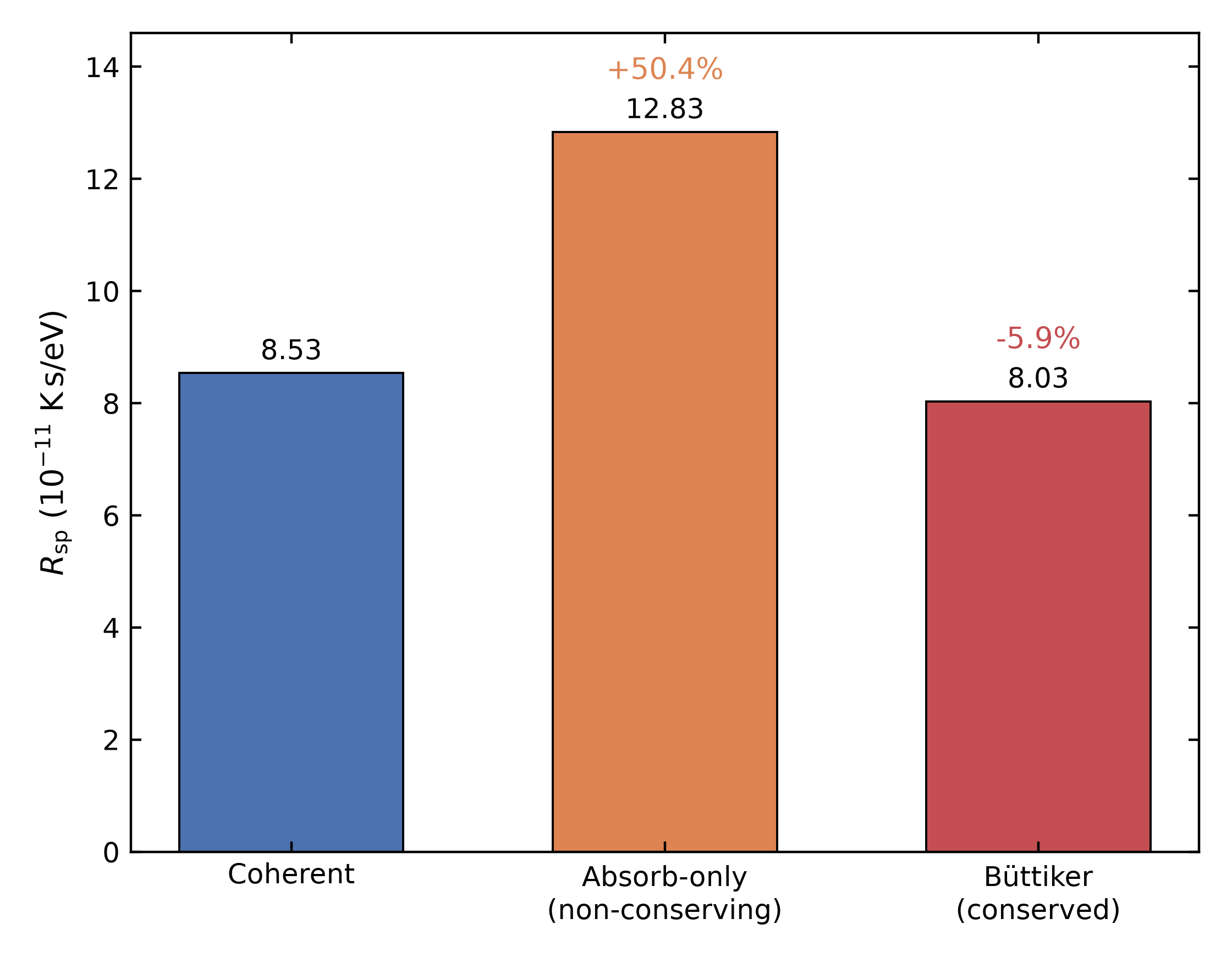}
\caption{Mechanism decomposition of the net spreading resistance at
$N_X=12$, in units of $10^{-11}$~K\,s/eV. The coherent value is $8.53$.
The non-conserving absorb-only protocol, which retains retarded
absorption but omits reinjection, gives $12.83$ ($+50.4\%$). The
conserved B\"uttiker protocol, which adds local-equilibrium reinjection,
gives $8.03$ ($-5.9\%$). Retarded absorption and thermalizing reinjection
are two large opposing effects that nearly cancel, leaving only a small
net change in the integrated resistance.}
\label{fig5}
\end{figure}

The three-protocol comparison in \figref{fig5} separates the two halves
of the conserved probe and explains the small net value. The non-conserving
absorb-only probe, which keeps the retarded absorption but omits
reinjection, raises $R_{\mathrm{sp}}$ by about $50.4\%$, because removing
energy from the AlN layer without returning it interrupts the lateral wave
path and leaks energy locally. The conserved B\"uttiker probe, which
reinjects that energy in a local-equilibrium state, gives the net
$-5.9\%$. The local-equilibrium reinjection therefore acts in the opposite
direction to the absorption and nearly cancels it; the conserved result is
the small residual of two large opposing effects. In a conserved system
the two operations cannot be separated, so there is no conserved
``pure-dephasing'' observable, and the absorb-only value is explicitly a
non-conserving diagnostic rather than a physical state.

There is a clear physical reason the net resistance stays nearly fixed.
The net conductance and resistance are traces over all frequencies and
internal degrees of freedom, whereas the phase and standing-wave
information resides primarily in the off-diagonal ($r\neq r'$)
interference terms of the retarded Green's function. The trace summation
and frequency integration average over the path-dependent phases, so a
qualitative rearrangement of the internal wave field produces only a small
change in the integrated quantity. The short propagation distance inside a
single $0.525$~nm AlN block, together with the dominant interface and
contact transmission, further limits how much the internal phase can alter
the source-to-sink transport. The wave field changes dramatically while
the net transport does not.

\subsection{Anharmonic anchors and energy conservation}
First-principles anharmonicity provides an independent anchor. Embedding
the RTA linewidths as fixed imaginary self-energies while retaining the
zero-current self-consistency changes $R_{\mathrm{sp}}$ by only
$-0.93\%$, and the fully self-consistent Born treatment built from the
bulk third-order force constants changes it by $-1.84\%$. The real
frequency shift is not propagated into the 2D solver and bulk rather than
interface third-order force constants are used, so this is a bulk-anharmonic
anchor rather than a full interface-anharmonic NEGF; its sub-two-percent
magnitude is consistent with the linewidth criterion and confirms that
the coherent field survives at $300$~K. The steady-state fields also
conserve energy: on every source- and probe-free block the sum of bond
currents vanishes to a relative imbalance of about $10^{-4}$, while each
floating-probe group has zero net current at machine round-off, and the
effective transmission is non-negative across the spectrum.

\section{Conclusions}

Using harmonic atomistic Green's functions with a controlled B\"uttiker
phase switch, in 1D cross-plane and 2D $x$--$z$ geometries of the real
asymmetric AlGaN/AlN/GaN stack, we have established the following.

\begin{enumerate}
\item The 1D wave field is strongly phase sensitive. A single AlN block
forms a Fabry--P\'erot cavity that lowers the coherence indicator from
near unity to about $0.3$ and then holds it on a low plateau, while the
phase-randomized conductance changes by only about $6\%$; chemical
interdiffusion removes the phase sensitivity and partly restores the
conductance.
\item The coherent field survives at $300$~K. The first-principles
anharmonic linewidths lie one to two orders of magnitude below the
HEMT cavity-resonance width, so the resonances are not washed out.
\item Spatial coherence is genuinely present in the 2D geometry. The
coherent field is delocalized, with a low inverse participation ratio,
sharp $\pm k$ standing-wave components, a coherence length of about
$1.2$~nm, and laterally spreading eigenchannels, and these features are
systematically removed by phase randomization.
\item The net spreading resistance is nevertheless only weakly affected.
A conserved AlN-only probe changes it by $-5.9\%$ at $N_X=12$ and
$-7.5\%$ at $N_X=24$, every frequency band changes by only a few percent
in the same direction, and the result is converged with respect to grid
and probe strength.
\item The small net value is the residual of two large opposing effects.
Absorb-only absorption raises the resistance by about $50\%$, while
local-equilibrium reinjection lowers it, and the two nearly cancel;
because the integrated resistance is a trace over frequencies and internal
degrees of freedom while phase resides in the off-diagonal terms, it is
intrinsically insensitive to the internal wave field.
\item First-principles anharmonic anchors change the spreading resistance
by less than $2\%$, and the fields conserve energy to high precision.
\end{enumerate}

The diagnostics and the resistance decomposition are protocol-defined:
they hold under the stated diffuse side-boundary treatment, harmonic force
constants, and the $k_y=0$ projection, which affects the absolute
conductance but not the conclusion. Within these bounds, spatial wave
coherence is real in the sub-nanometre AlN monolayer but does not control
the net lateral spreading: it coexists with the AlN lateral-shunt
mechanism rather than overturning it, and it introduces no separate
thermal penalty. A treatment using interface third-order force constants
that also propagates the real frequency shift, together with full
out-of-plane wavevector sampling, remains for future work.

\begin{center}\textbf{DATA AVAILABILITY STATEMENT}\end{center}
\noindent The data supporting the findings of this study are available from the corresponding author upon reasonable request.

\begin{center}\textbf{COMPETING INTEREST}\end{center}
\noindent The authors declare no competing interests.

\begin{center}\textbf{AUTHOR CONTRIBUTIONS}\end{center}
\noindent \textbf{Daosheng Tang}: Conceptualization, Methodology, Software, Formal analysis, Data curation, Visualization, Writing -- original draft, Funding acquisition. \textbf{Rui Hu}: Investigation, Validation, Writing -- review \& editing.

\begin{center}\textbf{ACKNOWLEDGMENTS}\end{center}
\noindent This work was financially supported by the National Natural Science Foundation of China (Nos.~52206105).

\bibliographystyle{unsrt}
\bibliography{references}

\end{document}